# In situ probe of global magnetic field noise in cryogenic environments using a highly coherent spin qubit in silicon

Hyoju Hwang[1], Shinwoo Lee[1], Hanseo Sohn[1], Hyeongyu Jang[1], Jaemin Park[1], Changgyu Mun[1], Changmin Hwang[1], Lucas E. A. Stehouwer[2], Davide Degli Esposti[2], Giordano Scappucci[2], and Dohun Kim[1]*

*[1]NextQuantum Center, Department of Physics and Astronomy, and Institute of Applied Physics, Seoul National University, Seoul 08826, Korea*

*[2]QuTech and Kavli Institute of Nanoscience, Delft University of Technology, PO Box 5046, 2600 GA Delft, The Netherlands*

*Corresponding author: dohunkim@snu.ac.kr

## Abstract

Distinguishing global magnetic-field noise from device-intrinsic noise is essential for understanding coherence limitations in semiconductor spin qubits. Here, two spin qubits with distinct decoherence characteristics, including a highly coherent qubit, are used to investigate the impact of global magnetic-field noise by comparing persistent and driven operation of a superconducting magnet. Analysis of qubit coherence, resonance-frequency noise spectra, and interqubit correlations reveals strongly correlated qubit-frequency fluctuations associated with global magnetic-field noise during driven operation. At an applied magnetic field of 0.44 T, the measured current fluctuations from the magnet power supply limit $T_2^*$ to approximately 2 μs, while Bayesian frequency feedback restores qubit coherence to 58% of its persistent-mode reference value. These results quantitatively assess the coherence limitations imposed by magnet-current instability and demonstrate active frequency feedback as a compensation strategy to mitigate the resulting coherence degradation.

# 1. Introduction

Silicon quantum-dot spin qubits have emerged as a promising platform for scalable quantum computing owing to their small physical footprint, electrical controllability, and compatibility with established semiconductor fabrication technologies [1–4]. In isotopically enriched 28Si, nuclear-spin-induced magnetic noise can be strongly suppressed, making other sources of qubit-frequency noise, including charge noise, increasingly important in limiting coherence [5–7]. As such material- and device-level noise sources are progressively reduced, noise originating from the surrounding experimental environment becomes increasingly relevant for long-term stable qubit operation.

Magnetic-field stability can strongly influence both qubit coherence and frequency stability because the resonance frequency of a spin qubit depends directly on the external magnetic field. Recent studies have shown that the operating mode and long-term drift of superconducting magnets can affect coherence time and interqubit frequency correlations, respectively [8–10]. These observations indicate that the magnetic-field generation system itself can constitute an important source of technical noise for spin-qubit operation.

External magnetic-field fluctuations are expected to generate spatially correlated noise across qubits. Recently, interqubit correlation analysis has emerged as a useful approach for identifying the origins of qubit noise. However, in previously studied silicon spin-qubit devices, substantial correlations have also been observed to arise from device-internal noise sources [11–14]. Consequently, it has remained challenging to distinguish the contribution of global magnetic-field noise from other noise sources.

Here, we exploit a highly coherent qubit that is insensitive to device-level noise and weakly correlated with a neighboring qubit to disentangle the contribution of global magnetic-field noise. Analysis of the interqubit correlation and noise power spectra under two different modes of superconducting solenoid magnet operation enables us to identify and assess the contribution of global magnetic-field noise to qubit decoherence. At an applied magnetic field of 0.44 T, the measured current fluctuations in the commercial magnet power supply correspond to the inhomogeneous dephasing time ($T_2^*$) of approximately 2 μs, providing a quantitative estimate of the coherence limitation imposed by magnet-current instability during driven operation. We further demonstrate that active feedback control based on Bayesian frequency estimation can compensate for the resulting resonance-frequency fluctuations and partially restore qubit coherence under current-driven operation of the superconducting solenoid magnet, reaching approximately 58% of the persistent-operation reference value. These results show the utility of a highly coherent qubit as a diagnostic tool for identifying the contribution of external magnetic-field noise to qubit decoherence during driven magnet operation. Such diagnostics can further guide the development of compensation strategies to mitigate the resulting coherence degradation, with active frequency feedback control providing one such approach.

## 2. Magnet Operation and Device

### 2.1 Magnetic-Field Generation and Stability

Stable magnetic fields are important across a range of quantum platforms because the energy levels of atomic and spin states can depend on the magnetic field. In systems using the Zeeman splitting, magnetic-field fluctuations can directly induce variations in the transition frequency, leading to dephasing and limiting qubit coherence.

In trapped-ion, neutral-atom, and other quantum platforms employing current-driven magnetic-field generation, technical noise originating from current-source instability, switching power supplies, mains interference, and ground loops has been reported to contribute to magnetic-field fluctuations and limit the coherence of field-sensitive transitions [15–19]. To mitigate these fluctuations, active stabilization techniques, including feedback and feedforward control, and auxiliary compensation coils, have been developed [16–20].

Permanent magnets provide an alternative with excellent long-term field stability but generally offer limited field tunability [21]. More recently, mechanically adjustable room-temperature permanent magnets placed outside the cryostat have been demonstrated to enable fine-tuning of the magnetic field orientation experienced by qubits [22]. Such approaches, however, require additional mechanical positioning hardware and remain constrained by the achievable field strength and tuning range at the sample position.

Superconducting magnets provide another approach that combines access to large, tunable magnetic fields with the possibility of persistent-current operation. In this work, we applied an in-plane magnetic field of 0.44 T using a superconducting solenoid magnet. Figure 1a,b schematically illustrate the two magnet operating modes, which are determined by the state of a heater-controlled persistent switch. In the driven mode, the switch is resistive, and an external power supply continuously supplies and regulates the magnet current. In the persistent mode, the switch is superconducting and forms a closed loop with the magnet coil, allowing the current to circulate without continuous supply from the external power source.

Although the nominal magnetic field is identical in both modes, the mechanisms governing their temporal field stability differ. In the driven mode, current ripple or fluctuations originating from the external power supply can be transferred to the magnet current and consequently to the magnetic field [23]. In the persistent mode, small residual resistance at superconducting joints can lead to a gradual decay of the circulating current and a corresponding long-term magnetic-field drift [24]. Nevertheless, the circulating current remains isolated from instantaneous power-supply current fluctuations, providing a highly stable magnetic-field environment. However, this advantage comes at the cost of additional operational steps: the persistent switch must be heated into the resistive state, the magnet current ramped to a new target value, and the switch subsequently cooled to re-establish the persistent state. Thus, when continuous or repeated magnetic-field tuning is required, driven operation remains a practical choice, despite its greater susceptibility to technical fluctuations associated with the current-generation and regulation system.

This trade-off motivates methods for directly diagnosing the magnetic-field noise relevant to qubit operation and strategies for mitigating its impact under driven magnet operation. In this work, rather than introducing an additional magnetometer, we use a highly coherent spin qubit itself as an in-situ probe of the magnetic environment. By investigating the impact of magnetic-field noise on qubits under driven magnet operation, we characterize the magnetic environment experienced by the qubits and demonstrate an approach to mitigating its impact on qubit coherence.

## 2.2. Device and Measurement

For this approach, decoherence arising from device-intrinsic noise must be sufficiently suppressed to clearly resolve the influence of external magnetic-field fluctuations on qubit coherence. The two-qubit device used in this study (Figure 1c) is well suited for this purpose, as the right qubit, $Q_{\mathrm{R}}$, exhibits reduced sensitivity to device noise and consequently a long coherence time, as explained below. By exploiting this characteristic, we analyzed qubit coherences and interqubit correlations to disentangle the contribution of external magnetic-field noise from other noise sources.

We fabricated the device in an isotopically purified $^{28}Si/SiGe$ heterostructure with a residual $^{29}Si$ concentration of 800 ppm and equipped it with a Co micromagnet [25,26]. The micromagnet-generated spatially varying stray field separates the two qubits' resonance frequencies, enabling individual qubit addressability via electric-dipole spin resonance (EDSR)-based control [27,28]. However, the micromagnet-induced magnetic-field gradients also make the qubits susceptible to charge noise by transducing charge-noise-induced electron displacements into effective magnetic-field fluctuations [5,29]. Consistent with this trade-off, the left qubit, $Q_L$, located in the neighboring plunger gate region, exhibited a relatively short $T_2^*$ of approximately 3.7 μs. In contrast, $Q_R$ was positioned at a decoherence sweet spot where the local gradient of the longitudinal stray field is minimized, enabling a much longer $T_2^*$ of up to 67 μs [30].

For spin readout, we used parity-mode Pauli spin blockade (PSB) near the (1, 3) – (0, 4) charge transition to map the two-qubit spin parity onto distinct charge states, enabling discrimination between even-parity ($|\uparrow\uparrow\rangle$, $|\downarrow\downarrow\rangle$) and odd-parity ($|\uparrow\downarrow\rangle$, $|\downarrow\uparrow\rangle$) spin configurations [31–33]. A detuning pulse was applied from the (1, 3) charge configuration toward the (0, 4) region, where the presence or absence of parity-dependent charge latching within the PSB readout window allowed us to distinguish between even- and odd-parity states. The resulting charge states were detected by radio-frequency (RF) reflectometry using a charge-sensor dot located to the right of the qubits [34,35].

In Ramsey measurements, we initialized the two qubits to have odd parity. Following an initial parity measurement, a $\pi$ pulse was applied to one of the qubits whenever even parity was detected, and this measurement-and-feedback procedure was repeated until odd parity was confirmed. In contrast, for Bayesian frequency estimation used in both noise analysis and frequency-feedback experiments, we omitted the repeated initialization procedure to maintain a fixed measurement cycle duration for noise analysis and to enable faster frequency feedback. Instead, we determined the measurement outcome from the change in parity between the initial and final readouts. We assigned the resulting binary outcomes to 0 when the parity remained unchanged and to 1 when it changed.

## 3. Results and Discussion

### 3.1. Coherence and Resonance Frequency Stability

We first compared qubit coherence and resonance-frequency stability between the two magnet-operation modes. Figure 2a shows $T_2^*$ extracted from Ramsey interference measurements. $Q_{\mathrm{L}}$ exhibits a relatively short $T_2^*$ of 3.7 μs in the persistent mode, which decreases to 2 μs in the driven mode. The short coherence times of $Q_{\mathrm{L}}$, explained by the large decoherence gradient at its location, are comparable to those reported for similar devices [10, 30, 31, 36]. To clearly resolve the impact of global magnetic-field noise on qubit coherence, the coherence time limited by other noise sources should be sufficiently long compared with that limited by global magnetic-field fluctuations. Therefore, given the already short $T_2^*$ of $Q_{\mathrm{L}}$ in the persistent mode, it is difficult to unambiguously attribute the additional reduction in the driven mode to global magnetic-field noise, as the measured $T_2^*$ depends not only on the device's properties but also on experimental conditions such as acquisition time and device tuning [4,6,37]. In principle, extending the acquisition time could allow the measured $T_2^*$ to approach its ergodic value as progressively slower noises are sampled. However, in practice, approaching the ergodic limit for every measurement would require prolonged data acquisition, making it difficult to ensure such conditions consistently.

In contrast, $Q_R$ exhibits a substantially longer $T_2^* = 67$ μs, exceeding the previously reported value of approximately 20 μs for comparable micromagnet-based Si/SiGe qubits [5]. Such a long coherence time is enabled by sweet-spot operation, where the qubit sensitivity to charge noise is strongly suppressed since the longitudinal field gradient is minimized [30]. Notably, $T_2^*$ of $Q_R$ is markedly reduced to 2.5 μs when the magnet is switched from the persistent to the driven mode. The exceptionally long coherence time of $Q_R$ in the persistent mode makes the impact of noise in the driven mode easier to detect. This pronounced coherence degradation provides an initial indication of the noise associated with driven magnet operation and a starting point for diagnosing magnetic-field noise through qubit measurements.

Figure 2b shows representative windows of the resonance-frequency fluctuation traces for both qubits, acquired over 3 hours using repeated Bayesian frequency estimation based on Ramsey measurements. The frequencies of the two qubits in each operating mode were tracked simultaneously using an interleaved Ramsey sequence [13]. In the persistent mode, $Q_R$ shows relatively small fluctuations of approximately 50 kHz, whereas $Q_L$ exhibits substantially larger fluctuations of approximately 320 kHz. Upon switching to the driven mode, an additional slow oscillatory component emerges simultaneously in both qubits, with a characteristic fluctuation of approximately 740 kHz and a period of several minutes.

Figure 2c shows the noise power spectral densities (PSDs) of the corresponding estimated resonance frequency fluctuation traces. The frequency-noise PSDs of both qubits increase in the driven mode. In particular, $Q_R$, which shows a lower PSD than $Q_L$ in the persistent mode, shows a substantial increase in noise and reaches a level comparable to $Q_L$ in the driven mode. Pronounced spectral features common to both qubits appear near 4.5 mHz, corresponding to the slow oscillatory component observed in the time traces in Figure 2b.

Additional peaks near integer multiples of 4.5 mHz, including the feature near 9 mHz, are consistent with higher harmonics of this oscillation.

To further investigate the association between the common component of the qubit-frequency noise and the magnetic-field noise observed in the driven mode, we recorded the output current reported by the magnet power supply (Oxford Instruments Mercury iPS). The current fluctuations are converted into corresponding qubit-frequency fluctuations through the magnet current-to-field conversion $\delta B_{\mathrm{ext}} = \delta I/K$ with the conversion factor $K = 21.763\ \mathrm{A\ T^{-1}}$ and the Zeeman relation $hf_{\mathrm{res}} = g\mu_{\mathrm{B}}B$ ($g$ is the electron g-factor, $\mu_{\mathrm{B}}$ is the Bohr magneton). The lower panel in Figure 2c shows the noise PSD derived from the magnet power supply output current. The magnet output current spectrum exhibits spectral features at frequencies corresponding to the slow oscillatory components observed in the PSDs of both qubits. This spectral correspondence provides additional evidence that the qubit frequency noise observed in the driven mode is associated with the magnet system.

In current-driven magnet operation, technical noise from the magnet power supply can affect magnetic-field stability. The magnet power supply used here regulates the magnet current through a feedback loop incorporating a temperature-controlled current-sense resistor. The observed spectral feature may therefore originate from the current-feedback system. Notably, as shown in the inset of Figure 2c, the spectral peak shifts with changes in laboratory temperature (20 °C and 24 °C), suggesting that the current-control system is temperature-dependent. These observations highlight the importance of careful design and optimization of the power supply's internal current-feedback loop for achieving high magnetic-field stability during driven magnet operation.

## 3.2. Noise Correlation

The auto-PSD of an individual qubit characterizes the magnitude and frequency dependence of the noise experienced by that qubit, but it is insufficient to uniquely identify the physical origin of the noise, since different noise mechanisms can exhibit similar frequency dependences. Frequency-resolved cross-correlation analysis provides additional information on the spatial character of the noise and can therefore help constrain its possible physical origin. To quantify the correlation between the resonance frequency fluctuations of $Q_{\mathrm{R}}$ and $Q_{\mathrm{L}}$, we calculate their cross-PSD, $C_{\mathrm{RL}}(f) = \int_{-\infty}^{\infty} d\tau \, e^{2\pi i f \tau} \langle \delta f_{\mathrm{R}}(t) \delta f_{\mathrm{L}}(t + \tau) \rangle$. The normalized cross-PSD is defined as $r(f) = C_{\mathrm{RL}}(f)/\sqrt{S_{\mathrm{R}}(f) S_{\mathrm{L}}(f)}$ where $S_{\mathrm{R}}(f)$ and $S_{\mathrm{L}}(f)$ are the auto-PSDs of the resonance-frequency fluctuations of $Q_{\mathrm{R}}$ and $Q_{\mathrm{L}}$, respectively. In general, $r(f)$ is a complex quantity and can be expressed as $r(f) = |r(f)| e^{i\phi_{\mathrm{RL}}(f)}$. The magnitude $|r(f)|$, which we refer to here as the correlation strength, quantifies the strength of spatial correlation relative to the total noise at each frequency. $|r(f)| = 0$ corresponds to uncorrelated noise, while $|r(f)| = 1$ represents perfect spatial correlation. The phase $\phi_{\mathrm{RL}}(f)$ describes the relative phase relation between the correlated signals. A phase $\phi_{\mathrm{RL}}(f) \approx 0$ corresponds to positive, in-phase correlation, whereas $\phi_{\mathrm{RL}}(f) \approx \pi$ corresponds to negative, out-of-phase correlation. Intermediate phase values can be interpreted as a relative time lag between the two signals [12,14]. The combination of correlation strength and phase therefore provides information on both the strength and nature of the correlated fluctuations. A strong interqubit correlation at a given frequency indicates the presence of a noise component that affects both qubits in a correlated manner, rather than fluctuations dominated by independent noise components. In particular, magnetic-field fluctuations that are approximately uniform over the spatial separation between the two qubits are expected to produce predominantly in-phase shifts of their resonance frequencies, giving rise to common frequency fluctuations [12].

Figure 3a,b show the magnitude and the phase of the normalized cross-PSD. In the persistent mode, the correlation strength remains low over most of the measured frequency range. In contrast, the interqubit correlation in the driven mode is substantially increased over the range, reaching a maximum value exceeding 0.9 near 4.5 mHz, corresponding to a common oscillatory component observed in both frequency traces and the individual PSDs. The emergence of these enhanced correlations in the driven mode indicates a noise contribution commonly coupled to both qubits. Notably, because $Q_{\mathrm{R}}$ exhibits a low noise level and small correlation with the neighboring qubit, $Q_{\mathrm{L}}$, in the persistent mode, the additional global noise in the driven mode produces a particularly pronounced contrast. This distinct response demonstrates that a device incorporating a highly coherent qubit with reduced sensitivity to device-level noise provides a useful tool for distinguishing global magnetic field noise from other noise sources.

In frequency ranges where the correlation strength is appreciable, the phase in Figure 3b provides information about the character of the correlated frequency fluctuations. When the correlation strength approaches zero, however, the cross-spectral phase becomes poorly defined and is therefore not physically interpreted [14]. In the persistent mode, the correlation strength is near zero, and the corresponding phase is therefore not interpreted. By contrast, the correlation strength in the driven mode exceeds 0.3 over a broad frequency range with phase remaining close to zero, indicating in-phase frequency fluctuations.

Taken together, the simultaneous slow oscillatory fluctuations observed in the frequency time traces, the common spectral features in the individual PSDs, and the strong in-phase interqubit correlation enable us to distinguish the contribution of global magnetic-field noise from predominantly device-intrinsic noise during driven magnet operation.

### 3.3. Active Frequency Feedback Control

The preceding results show that current-driven magnet operation introduces qubit resonance-frequency fluctuations consistent with global magnetic-field noise, thereby limiting qubit coherence. The magnet-current fluctuations exhibited an average standard deviation of $\sigma_I \sim 110\ \mu\mathrm{A}$ over successive 12-min acquisition windows. Assuming quasi-static Gaussian noise $T_2^* = 1/\sqrt{2}\pi\sigma_f$ with $\sigma_f = g\mu_{\mathrm{B}}\sigma_I/hK$, the corresponding $T_2^*$ ranged from 1.3 to 2 μs, with a mean of approximately 1.6 μs. These estimates do not exactly match the experimentally measured values, potentially reflecting uncertainties from the limited current-readback resolution of 0.1 mA and acquisition-time dependence of the frequency fluctuations. Such external magnetic-field noise can limit the qubit coherence time to approximately 2 μs, substantially diminishing the coherence benefits of isotopic purification, even when nuclear-spin-induced noise is substantially suppressed [5,38]. To achieve a coherence time ($T_2^*$ = 67 μs) comparable to that observed in the persistent mode, magnet-current fluctuations with a deviation below approximately $\sigma_I \sim 2.6\ \mu\mathrm{A}$ are required. As a first step toward mitigating the impact of this magnet-current noise on qubit coherence in the driven mode, we implemented active feedback control based on Bayesian frequency estimation.

Bayesian estimation has been used as a feedback technique to improve qubit performance by rapidly tracking and compensating for varying resonance frequencies in GaAs [39,40] and Si/SiGe spin qubits [12,29]. The estimation is based on N single-shot outcomes $(m_1, m_2, \cdots, m_N)$ from Ramsey measurements and the posterior distribution is

$$P(f|m_N, m_{N-1}, \cdots, m_1) \propto P_0(f) \prod_{k=1}^{N} \frac{1}{2}[1 + r_k(\alpha + \beta \cos(2\pi f t_k + \theta))] \qquad (1)$$

where $m_k$ is the single-shot outcome for the free-evolution time $t_k$, and $r_k$ is 1 or -1 depending on the occurrence of parity change. $\theta$ is the initial phase of off-resonance Ramsey oscillation, and $\alpha$ $(\beta)$ represents errors in the rotation axis on the Bloch sphere (visibility of Ramsey oscillation). A Gaussian prior distribution $P_0(f)$ is used in this experiment.

The feedback control sequence consists of a probe stage and an operation stage. In the probe stage, frequency estimation for one qubit takes approximately 32 ms from N = 101 single-shot outcomes, including the posterior-distribution update time. In the subsequent operation stage, the microwave frequency of the qubit control is adjusted to the estimated frequency. We performed the sequence alternately for both qubits. Therefore, the estimation-and-feedback control takes approximately 130 ms per feedback control. This duration could be further reduced by optimizing the measurement and control sequences [29].

The feedback experiment was performed under a different tuning condition from the preceding noise-spectroscopy measurements, following optical illumination and subsequent retuning. The persistent-mode coherence time $T_2^*$ = 40 μs for $Q_{\mathrm{R}}$ measured immediately prior to the feedback-control experiment was used as the reference. Figure 4 shows the effect of active feedback control based on Bayesian frequency estimation on the qubit resonance frequency and coherence time. Before feedback control in the driven mode, $T_2^*$ was 1.4 μs for $Q_R$ and increased to 23 μs, corresponding to an approximately 16-fold enhancement. The feedback control restored $T_2^*$ to approximately 58% of the persistent-mode reference value.

These results demonstrate that active frequency feedback provides a practical method for recovering qubit coherence degraded by the slow resonance-frequency fluctuations during driven magnet operation. Although coherence is not fully restored to the persistent-mode level, the substantial recovery of $T_2^*$ toward the persistent-mode reference indicates that active feedback can effectively compensate for the dephasing associated with the resonance-frequency fluctuations observed in the driven mode. However, relatively fast frequency fluctuations may not be fully compensated by the feedback, and such residual noise may partly account for the incomplete recovery to the persistent-mode level.

## 4. Conclusion

We disentangled the contribution of global magnetic field noise from other noise sources using a two-qubit device incorporating a highly coherent qubit that is insensitive to device-level noise. Compared with persistent-mode operation, driven-mode operation resulted in a pronounced reduction in qubit coherence and revealed a common spectral feature near 4.5 mHz in both qubits' resonance-frequency fluctuations and the magnet power supply current, accompanied by strong in-phase interqubit correlations. At an applied magnetic field of approximately 0.44 T, the magnet-current fluctuations exhibited an average standard deviation of approximately 110 μA, corresponding to an estimated dephasing time of approximately 1.6 μs under the quasi-static Gaussian noise approximation. This result highlights how technical magnetic-field noise can substantially limit qubit coherence, even in isotopically purified silicon devices. Furthermore, active frequency feedback based on Bayesian estimation, with a feedback cycle of approximately 130 ms, increased the coherence time of $Q_{\mathrm{R}}$ from 1.4 to 23 μs, representing an approximately 16-fold improvement and recovering 58% of its persistent-mode reference value. These results demonstrate that a substantial fraction of the coherence loss during driven magnet operation can be mitigated through active qubit-frequency stabilization without directly modifying the magnet current.

Conventional magnetic-field characterization typically relies on external magnetometers, whose use in cryogenic quantum-dot systems can be constrained by low-frequency noise, sensor-dependent operating ranges, limitations under strong background magnetic fields, and cryogenic integration requirements [41–43]. In contrast, we employed a highly coherent spin qubit as an in-situ probe to directly investigate the magnetic environment experienced by the qubit under actual operating conditions. By combining resonance-frequency tracking, interqubit noise correlations, and magnet power-supply current measurements, we experimentally identified the contribution of global magnetic-field noise to qubit-frequency fluctuations and coherence degradation. This approach enables magnet-related noise to be diagnosed directly in the cryogenic, high-field environment without requiring an additional magnetometer.

The magnetic-field dependence of the observed current fluctuations remains to be investigated, as the noise characteristics may vary with the magnet operating current. Further characterization of the magnet power supply and its current-regulation system may provide insight into the origin of the observed fluctuations and guide improvements in current stability. Reducing power-supply noise through improved current regulation and stabilization would offer an approach to mitigating decoherence without relying on qubit-frequency feedback. Alternatively, qubit-based in situ noise measurements could be integrated with an auxiliary compensation coil to actively suppress magnetic-field fluctuations themselves, extending the present approach from qubit-frequency correction to direct magnetic-field stabilization. Such developments could provide complementary routes toward diagnosing and mitigating magnet-related coherence limitations in cryogenic quantum systems.

## 5. Experimental Section

The device is operated in a dilution refrigerator (Oxford Instruments Triton-400) with a base temperature of approximately 45 mK. DC voltages are applied to the metal gates using low-noise DC sources (Stanford Research Systems SIM928). Baseband control pulses are generated by arbitrary waveform generators (Quantum Machines OPX+ and SDT QCU), and microwave pulses are generated using a signal generator (Quantum Machines Octave) equipped with a local oscillator and I/Q mixers. Both types of pulses are applied to selected gates through bias tees. The Quantum Universal Abstraction (QUA) framework is used for pulse sequence control and real-time data processing. RF carrier signals for charge sensing are generated by a lock-in amplifier (Zurich Instruments UHFLI). The reflected signals are amplified by 45 dB using two series-connected cryogenic amplifiers (Cosmic Microwave Technology CITLF2) and by an additional 25 dB using a room-temperature amplifier (Lotus Communication Systems LNA100M2P0G). The amplified signals are then demodulated by the UHFLI and digitized by the OPX+.

## Acknowledgements

This work was supported by grants from the National Research Foundation of Korea (NRF) funded by the Korean Government [Ministry of Science and ICT (MSIT)] (Grants RS-2023-00283291, RS-2023-NR077112, RS-2024-00413957, and Quantum Technology R&D Leading Program (Quantum Computing) (Grant RS-2024-00442994)), and a core center program grant funded by the Ministry of Education (No. 2021R1A6C101B418).

This research was conducted as part of an R&D project supported by SDT Inc. This work is supported by Global Research Cluster program of Samsung Advanced Institute of Technology. Part of the qubit measurements was performed using the SDT QCU supported by KAIT.

## Data Availability Statement

The data that support the findings of this study are available from the corresponding author upon reasonable request.

## Figures

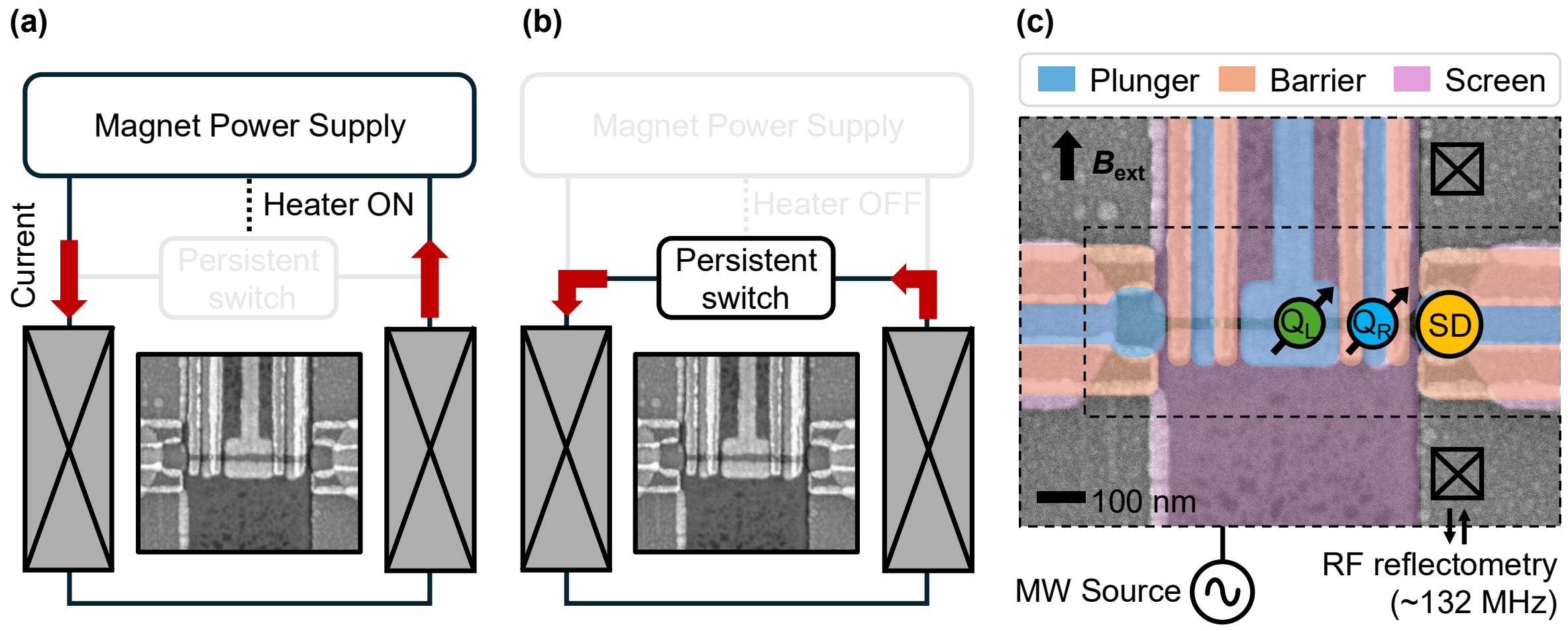

**Figure 1. Superconducting solenoid magnet operating modes and the two-qubit device.** (a) Schematic of the magnet in driven mode. With the heater on, the persistent switch, a heater-controlled superconducting element, is resistive, allowing the magnet current to be continuously supplied by the magnet power supply. (b) Schematic of the magnet in persistent mode. With the heater off, the switch becomes superconducting and forms a closed superconducting loop with the magnet coil, allowing the current to circulate persistently. (c) False-colored scanning electron microscope image of the device. Each colored region represents a gate electrode, and the black dashed line indicates the cobalt micromagnet on top of the device (not shown). A microwave is applied to a screen gate for electric-dipole spin resonance (EDSR)-based qubit control. An in-plane external magnetic field of 0.44 T, $B_{ext}$, is applied.

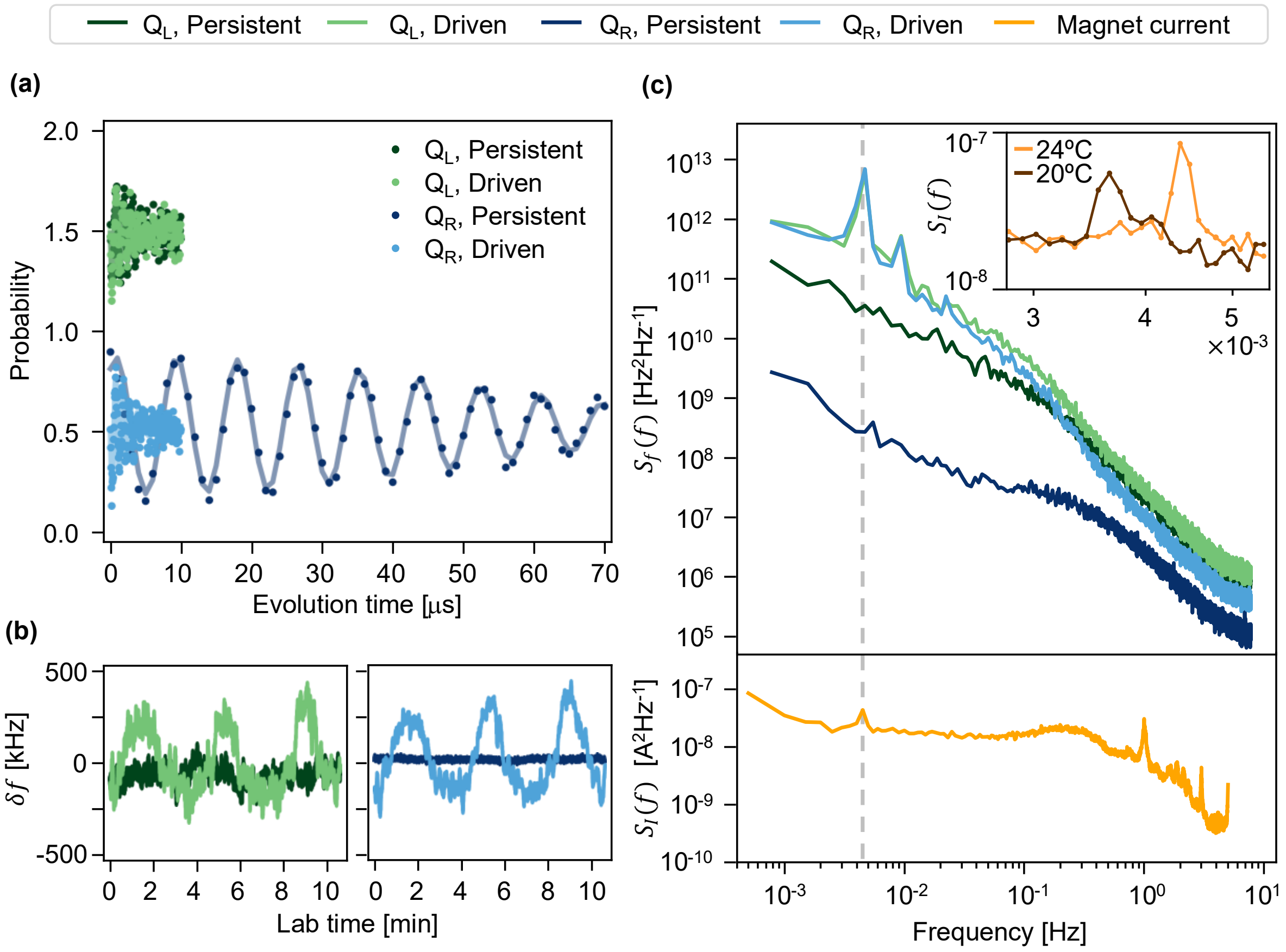

**Figure 2. Qubit coherence and resonance frequency noise of $Q_L$ and $Q_R$ in the different magnet operating modes.** (a) Ramsey oscillations of $Q_L$ (green) and $Q_R$ (blue) measured in the persistent (darker color) and driven (lighter color) modes of the superconducting magnet, comparing the inhomogeneous dephasing time $T_2^*$. Switching to the driven mode by activating the magnet persistent-switch heater drastically shortens the coherence time. The maximum $T_2^*$ of $Q_R$ is 67 μs in the persistent mode, compared to approximately 2.5 μs in the driven mode. The $T_2^*$ of $Q_L$ is slightly reduced from 3.7 μs (persistent mode) to 2 μs (driven mode). The $Q_L$ data are vertically offset for clarity. (b) Resonance frequency fluctuations in different magnet operating modes over tens of minutes. Both qubits exhibit pronounced periodic fluctuations in driven mode. (c) Power spectral densities (PSDs) of $Q_L$ and $Q_R$ (upper panel), calculated from time traces of resonance-frequency fluctuations acquired through repeated Bayesian frequency estimation based on Ramsey measurements. In the driven mode, both qubits exhibit increased

noise and a pronounced common spectral feature near 4.5 mHz. The lower panel shows the PSD of the magnet power-supply current fluctuations, which also exhibits a corresponding low-frequency spectral feature. The inset highlights the temperature-dependent shift of the low-frequency spectral feature between 20°C and 24°C. The gray dashed line indicates 4.5 mHz.

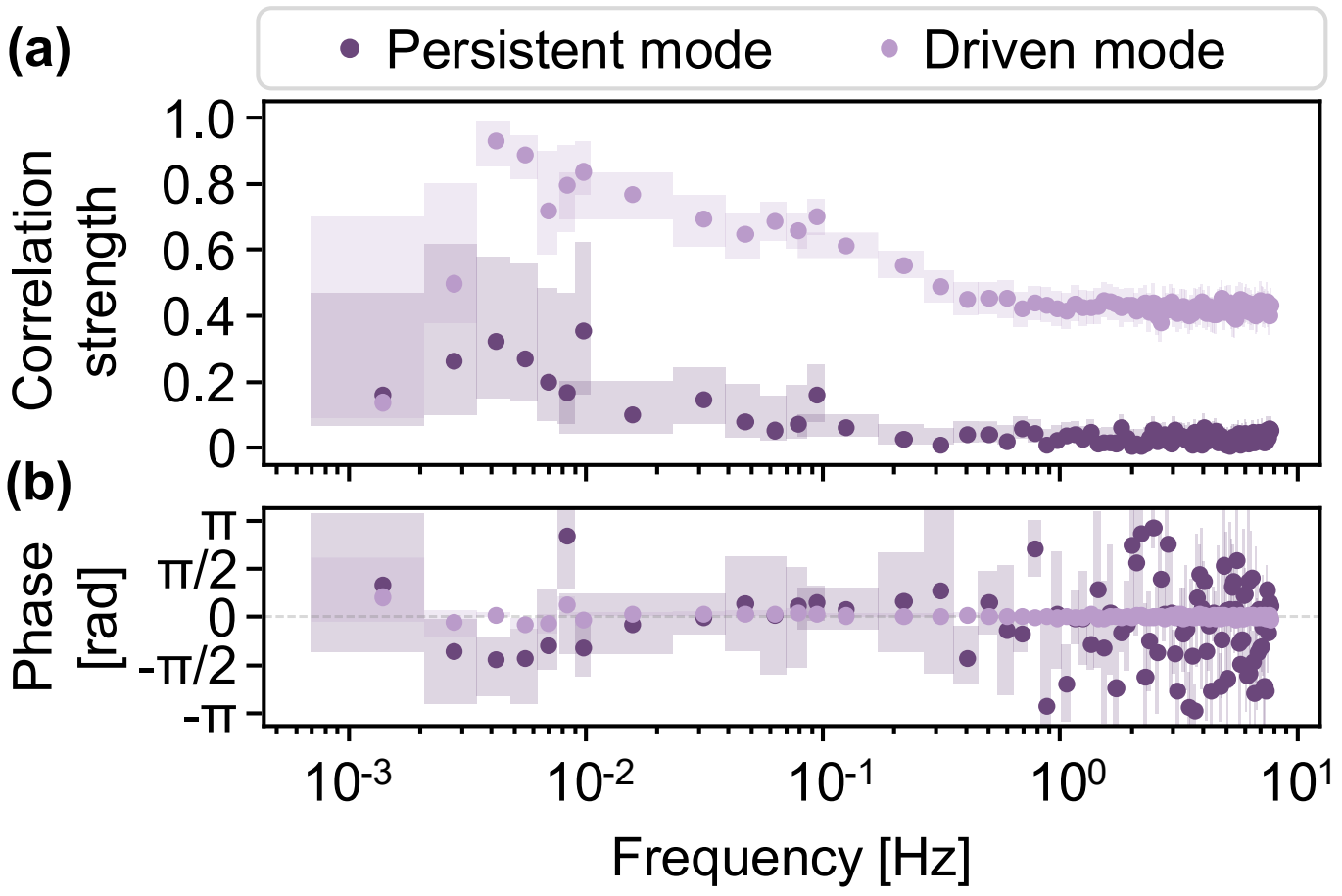

**Figure 3. Noise correlation between $Q_R$ and $Q_L$ in different magnet operating modes.** (a) Correlation strength and (b) phase in the persistent mode (darker) and in the driven mode (lighter). In the persistent mode, the correlation strength remains low over most of the measured frequency range. In contrast, the correlation strength in the driven mode exhibits a clearly finite amplitude, remaining above 0.3 with in-phase correlation over a broad frequency range. The maximum correlation strength exceeds 0.9 near 4.5 mHz, consistent with the periodic oscillation observed in the time traces. The gray dashed line in (b) indicates a zero phase. The shaded regions represent 90% confidence intervals.

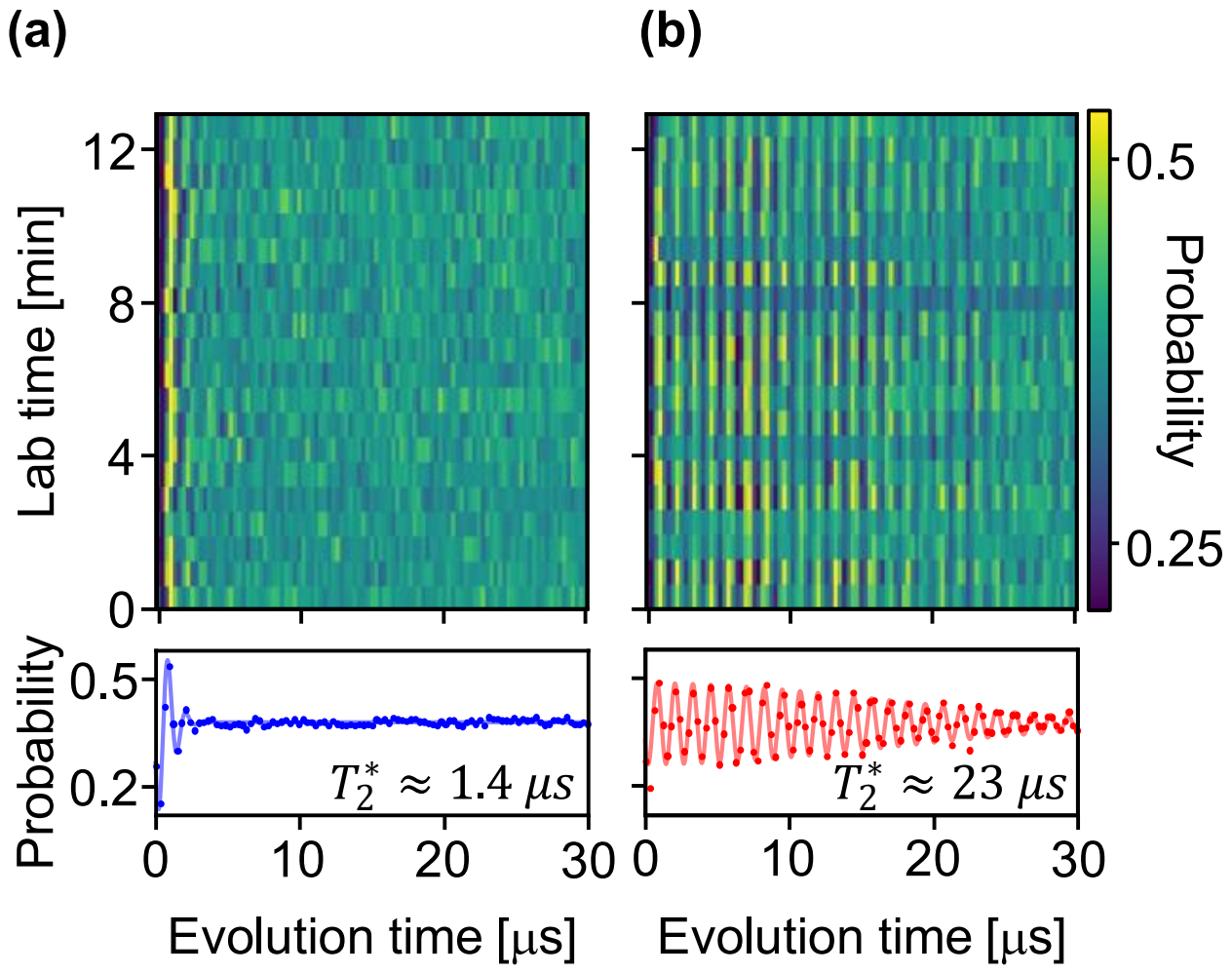

**Figure 4. Ramsey experiments without (a) and with (b) active feedback control based on Bayesian frequency estimation in the driven mode.** The active feedback stabilizes the qubit resonance frequency by compensating for slow frequency fluctuations, increasing $T_2^*$ from 1.4 μs to 23 μs in the driven mode.

## References

[1] D. Loss, D. P. DiVincenzo, *Phys. Rev. A* **1998**, *57*, 120.

[2] M. Veldhorst, H. G. J. Eenink, C. H. Yang, A. S. Dzurak, *Nat Commun* **2017**, *8*, 1766.

[3] G. Burkard, T. D. Ladd, A. Pan, J. M. Nichol, J. R. Petta, *Rev. Mod. Phys.* **2023**, *95*, 025003.

[4] S. Neyens, O. K. Zietz, T. F. Watson, F. Luthi, A. Nethwewala, H. C. George, E. Henry, M. Islam, A. J. Wagner, F. Borjans, E. J. Connors, J. Corrigan, M. J. Curry, D. Keith, R. Kotlyar, L. F. Lampert, M. T. Mądzik, K. Millard, F. A. Mohiyaddin, S. Pellerano, R. Pillarisetty, M. Ramsey, R. Savytskyy, S. Schaal, G. Zheng, J. Ziegler, N. C. Bishop, S. Bojarski, J. Roberts, J. S. Clarke, *Nature* **2024**, *629*, 80.

[5] J. Yoneda, K. Takeda, T. Otsuka, T. Nakajima, M. R. Delbecq, G. Allison, T. Honda, T. Kodera, S. Oda, Y. Hoshi, N. Usami, K. M. Itoh, S. Tarucha, *Nature Nanotech* **2018**, *13*, 102.

[6] T. Struck, A. Hollmann, F. Schauer, O. Fedorets, A. Schmidbauer, K. Sawano, H. Riemann, N. V. Abrosimov, Ł. Cywiński, D. Bougeard, L. R. Schreiber, *npj Quantum Inf* **2020**, *6*, 40.

[7] K. Eng, T. D. Ladd, A. Smith, M. G. Borselli, A. A. Kiselev, B. H. Fong, K. S. Holabird, T. M. Hazard, B. Huang, P. W. Deelman, I. Milosavljevic, A. E. Schmitz, R. S. Ross, M. F. Gyure, A. T. Hunter, *Science Advances* **2015**, *1*, e1500214.

[8] M. De Smet, Y. Matsumoto, A.-M. J. Zwerver, L. Tryputen, S. L. de Snoo, S. V. Amitonov, S. R. Katiraee-Far, A. Sammak, N. Samkharadze, Ö. Gül, R. N. M. Wasserman, E. Greplová, M. Rimbach-Russ, G. Scappucci, L. M. K. Vandersypen, *Nat. Nanotechnol.* **2025**, *20*, 866.

[9] J. T. Muhonen, J. P. Dehollain, A. Laucht, F. E. Hudson, R. Kalra, T. Sekiguchi, K. M. Itoh, D. N. Jamieson, J. C. McCallum, A. S. Dzurak, A. Morello, *Nature Nanotech* **2014**, *9*, 986.

[10] J. S. Rojas-Arias, L. C. Camenzind, Y.-H. Wu, P. Stano, A. Noiri, K. Takeda, T. Nakajima, T. Kobayashi, G. Scappucci, D. Loss, S. Tarucha, **2026**, DOI 10.48550/arXiv.2603.03051.

[11] J. S. Rojas-Arias, A. Noiri, J. Yoneda, P. Stano, T. Nakajima, K. Takeda, T. Kobayashi, G. Scappucci, S. Tarucha, D. Loss, *Phys. Rev. Lett.* **2026**, *136*, 027001.

[12] J. Yoneda, J. S. Rojas-Arias, P. Stano, K. Takeda, A. Noiri, T. Nakajima, D. Loss, S. Tarucha, *Nat. Phys.* **2023**, *19*, 1793.

[13] J. S. Rojas-Arias, Y. Kojima, K. Takeda, P. Stano, T. Nakajima, J. Yoneda, A. Noiri, T. Kobayashi, D. Loss, S. Tarucha, *npj Quantum Inf* **2025**, *12*, 9.

[14] J. S. Rojas-Arias, A. Noiri, P. Stano, T. Nakajima, J. Yoneda, K. Takeda, T. Kobayashi, A. Sammak, G. Scappucci, D. Loss, S. Tarucha, *Phys. Rev. Applied* **2023**, *20*, 054024.

[15] M. Zhao, A. Restelli, J. Tao, Q. Liang, I. B. Spielman, *AIP Advances* **2023**, *13*, 065309.

[16] T. Leopold, S. A. King, P. Micke, A. Bautista-Salvador, J. C. Heip, C. Ospelkaus, J. R. Crespo López-Urrutia, P. O. Schmidt, *Rev. Sci. Instrum.* **2019**, *90*, 073201.

[17] A. Hesse, K. Köster, J. Steiner, J. Michl, V. Vorobyov, D. Dasari, J. Wrachtrup, F. Jendrzejewski, *New J. Phys.* **2021**, *23*, 023037.

[18] Z.-X. Duan, W.-T. Wu, Y.-T. Lin, S.-J. Yang, *Rev. Sci. Instrum.* **2022**, *93*, 123201.

[19] D. R. Glenn, D. B. Bucher, J. Lee, M. D. Lukin, H. Park, R. L. Walsworth, *Nature* **2018**, *555*, 351.

[20] B. Merkel, K. Thirumalai, J. E. Tarlton, V. M. Schäfer, C. J. Ballance, T. P. Harty, D. M. Lucas, *Rev. Sci. Instrum.* **2019**, *90*, 044702.

[21] C. Adambukulam, V. K. Sewani, H. G. Stemp, S. Asaad, M. T. Mądzik, A. Morello, A. Laucht, *Rev. Sci. Instrum.* **2021**, *92*, 085106.

[22] C. X. Yu, B. van Straaten, A. S. Ivlev, V. John, D. R. Crielaard, S. D. Oosterhout, L. E. A. Stehouwer, F. Borsoi, G. Scappucci, M. Veldhorst, *Commun Phys* **2026**, *9*, 272.

[23] Y. Yanagisawa, H. Nakagome, M. Hosono, M. Hamada, T. Kiyoshi, F. Hobo, M. Takahashi, T. Yamazaki, H. Maeda, *Journal of Magnetic Resonance* **2008**, *192*, 329.

[24] Y. Takeda, H. Maeda, K. Ohki, Y. Yanagisawa, *Supercond. Sci. Technol.* **2022**, *35*, 043002.

[25] D. Degli Esposti, B. Paquelet Wuetz, V. Fezzi, M. Lodari, A. Sammak, G. Scappucci, *Appl. Phys. Lett.* **2022**, *120*, 184003.

[26] N. I. Dumoulin Stuyck, F. A. Mohiyaddin, R. Li, M. Heyns, B. Govoreanu, I. P. Radu, *Appl. Phys. Lett.* **2021**, *119*, 094001.

[27] M. Pioro-Ladrière, T. Obata, Y. Tokura, Y.-S. Shin, T. Kubo, K. Yoshida, T. Taniyama, S. Tarucha, *Nature Phys* **2008**, *4*, 776.

[28] J. Yoneda, T. Otsuka, T. Takakura, M. Pioro-Ladrière, R. Brunner, H. Lu, T. Nakajima, T. Obata, A. Noiri, C. J. Palmstrøm, A. C. Gossard, S. Tarucha, *Appl. Phys. Express* **2015**, *8*, 084401.

[29] J. Park, H. Jang, H. Sohn, J. Yun, Y. Song, B. Kang, L. E. A. Stehouwer, D. D. Esposti, G. Scappucci, D. Kim, *Nat Commun* **2025**, *16*, 78.

[30] S. Lee, H. Sohn, J. Park, H. Jang, J. Yun, J. Yoneda, L. E. A. Stehouwer, D. D. Esposti, G. Scappucci, D. Kim, **2026**, DOI 10.48550/arXiv.2609.15860.

[31] S. G. J. Philips, M. T. Mądzik, S. V. Amitonov, S. L. de Snoo, M. Russ, N. Kalhor, C. Volk, W. I. L. Lawrie, D. Brousse, L. Tryputen, B. P. Wuetz, A. Sammak, M. Veldhorst, G. Scappucci, L. M. K. Vandersypen, *Nature* **2022**, *609*, 919.

[32] K. Takeda, A. Noiri, T. Nakajima, L. C. Camenzind, T. Kobayashi, A. Sammak, G. Scappucci, S. Tarucha, *npj Quantum Inf* **2024**, *10*, 22.

[33] A. E. Seedhouse, T. Tanttu, R. C. C. Leon, R. Zhao, K. Y. Tan, B. Hensen, F. E. Hudson, K. M. Itoh, J. Yoneda, C. H. Yang, A. Morello, A. Laucht, S. N. Coppersmith, A. Saraiva, A. S. Dzurak, *PRX Quantum* **2021**, *2*, 010303.

[34] R. J. Schoelkopf, P. Wahlgren, A. A. Kozhevnikov, P. Delsing, D. E. Prober, *Science* **1998**, *280*, 1238.

[35] D. J. Reilly, C. M. Marcus, M. P. Hanson, A. C. Gossard, *Appl. Phys. Lett.* **2007**, *91*, 162101.

[36] I. Fernández de Fuentes, E. Raymenants, B. Undseth, O. Pietx-Casas, S. Philips, M. Mądzik, S. L. de Snoo, S. V. Amitonov, L. Tryputen, A. T. Schmitz, A. Y. Matsuura, G. Scappucci, L. M. K. Vandersypen, *PRX Quantum* **2026**, *7*, 010308.

[37] M. R. Delbecq, T. Nakajima, P. Stano, T. Otsuka, S. Amaha, J. Yoneda, K. Takeda, G. Allison, A. Ludwig, A. D. Wieck, S. Tarucha, *Phys. Rev. Lett.* **2016**, *116*, 046802.

[38] K. Takeda, J. Kamioka, T. Otsuka, J. Yoneda, T. Nakajima, M. R. Delbecq, S. Amaha, G. Allison, T. Kodera, S. Oda, S. Tarucha, *Science Advances* **2016**, *2*, e1600694.

[39] T. Nakajima, A. Noiri, K. Kawasaki, J. Yoneda, P. Stano, S. Amaha, T. Otsuka, K. Takeda, M. R. Delbecq, G. Allison, A. Ludwig, A. D. Wieck, D. Loss, S. Tarucha, *Phys. Rev. X* **2020**, *10*, 011060.

[40] M. D. Shulman, S. P. Harvey, J. M. Nichol, S. D. Bartlett, A. C. Doherty, V. Umansky, A. Yacoby, *Nat Commun* **2014**, *5*, 5156.

[41] N. Žurauskienė, *Sensors (Basel)* **2023**, *23*, 2939.

[42] Y. Zhang, Q. Hao, G. Xiao, *Sensors* **2019**, *19*, 3537.

[43] N. Rotheudt, J.-F. Fagnard, P. Harmeling, P. Vanderbemden, *Cryogenics* **2023**, *133*, 103693.

## Materials & Correspondence

Correspondence and requests for materials should be addressed to D.K. (dohunkim@snu.ac.kr ).